\RequirePackage{fix-cm}
\documentclass[twocolumn,epjc3]{svjour3}
\journalname{Eur. Phys. J. C}
\usepackage{amsmath,amssymb,graphicx,bm,booktabs}
\providecommand{\thanksref}[1]{}
\providecommand{\thankstext}[2]{}
\usepackage[dvipsnames]{xcolor}
\makeatletter
\newcommand\@strikeword[1]{\setbox0\hbox{#1}\rlap{\rule[0.55ex]{\wd0}{0.5pt}}\box0}
\def\@delwords#1 #2\@nil{\@strikeword{#1}\ifx\relax#2\relax\else\ \@delwords#2\@nil\fi}
\newcommand{\del}[1]{{\color{red}\@delwords#1 \@nil}}
\makeatother

\usepackage[colorlinks=true,linkcolor=blue,citecolor=blue,urlcolor=blue]{hyperref}
\newcommand{\GeV}{\,\mathrm{GeV}}

\begin{document}

\title{Landau model of the electroweak phase transition}

\author{Johann Rafelski\thanksref{e1,addr1}
\and
Jeremiah Birrell\thanksref{addr2}}

\thankstext{e1}{e-mail: johannr@arizona.edu}

\institute{Department of Physics, The University of Arizona, Tucson, AZ 85721, USA\label{addr1}
\and
Department of Mathematics, Texas State University, San Marcos, TX 78666, USA\label{addr2}}

\date{20 December 2026}

\maketitle

\begin{abstract}
Lattice simulations of the Standard Model show that the Higgs vacuum, which gives elementary particles their mass, melts smoothly in the primordial Universe near $160$\,GeV. We show that the lattice condensate follows Landau's theory of continuous phase transitions, with a quartic coupling close to the vacuum value of the Higgs self-coupling. We then trace this result to its origin in the Standard Model: At the transition temperature, screening of the electroweak fields by the plasma within the considered precision eliminates the term that would produce a first-order transition, the logarithms of the field cancel between vacuum and thermal contributions at one loop, and the quartic coefficient stays positive. Including the thermal fluctuations of the Higgs field, we obtain a continuous Landau transition at $T_c=160.5$\,GeV, within the lattice range $159.5\pm 1.5$\,GeV.
\end{abstract}

\section{Introduction}
In 1937 Landau proposed that near a continuous phase transition the free energy can be written as a power series in an order parameter, with coefficients that depend smoothly on temperature~\cite{Landau:1937obd,Landau:1980mil}. The model predicts that the order parameter vanishes as the square root of $T_c-T$. This behavior is well studied as it describes properties of magnets, superconductors and liquid crystals near their transitions~\cite{Goldenfeld:1992qy}.

The quest to understand the origin of baryon number in the Universe~\cite{Sakharov:1967dj,Kuzmin:1985mm,Shaposhnikov:1987tw,Rubakov:1996vz} has underpinned the question about the nature of phase transitions that the expanding Universe has experienced~\cite{Hagedorn:1970ojv,Kirzhnits:1972ut,Weinberg:1974hy,Dolan:1973qd,Linde:1978px,Witten:1984rs,Rafelski:2015xej}. It has motivated the extensive exploration using lattice gauge theory of the two important epochs, the emergence of matter from QGP~\cite{Aoki:2006we,Borsanyi:2010bp,HotQCD:2018pds}, and the emergence of elementary particle mass as described by the Standard Model of particle physics~\cite{Kajantie:1996mn,DOnofrio:2015gop}. In this work we will address the latter case by taking a second look at the available lattice data. 

As the Universe cooled through $T\approx160\GeV$ the Higgs vacuum condensate formed, whose present value is $v_0=246.220\GeV$ (all Standard-Model particle data follow PDG-2026 values~\cite{ParticleDataGroup:2026mpi}), and the elementary particles acquired their masses,\begin{equation}
m_i(T)=m_i\,\frac{v(T)}{v_0},\label{eq:scaling}
\end{equation}
where $m_i$ is the present-day mass. Lattice simulations using the measured Higgs mass find a smooth crossover~\cite{Kajantie:1996mn,DOnofrio:2015gop}. 

We show that outside the crossover region with width of a few GeV, the condensate obtained by lattice simulation follows the Landau law, with the transition temperature taken from the lattice and all other coefficients fixed by textbook physics and the measured masses. One can argue that a gauge theory has no order parameter in the strict sense~\cite{Elitzur:1975im,Fradkin:1978dv}. However the temperature dependent Higgs condensate $v(T)$ can be measured by a physical quantity, the mass of the top quark. Considered in this manner $v(T)$ can be seen to effectively play the role of Landau's order parameter.

Considering in detail the thermal properties of the Standard Model we then explain in Secs.~\ref{sec:SMfree} and \ref{sec:why} how the cosmic particle plasma removes the terms that otherwise make the free energy of a gauge theory non-analytic at the phase boundary where the condensate melts. Our analysis relies only on the lattice data and on already known standard results of thermal field theory. Specifically, we evaluate the Standard-Model free energy with the measured masses and show, term by term, that the Landau form is intrinsic to electroweak theory in the plasma. In Sec.~\ref{sec:br} we add the fluctuations of the Higgs field, which determine the transition temperature.

\section{Landau's model}\label{sec:landau}
Consider a Landau model with order parameter $M$ of the form
\begin{equation}
F(M,T)=F_0(T)+\frac{a}{2}(T^2-T_c^2)M^2+\frac{b}{4}M^4 ,\label{eq:landau}
\end{equation}
with $a,b>0$. Below $T_c$ the free energy is lowest at
\begin{equation}
M_0^2=\frac{a}{b}\,(T_c^2-T^2)\simeq \frac{2aT_c^2}{b}\,(1-T/T_c)\,,\label{eq:M0}
\end{equation}
with the approximation holding for $T\simeq T_c$. From Eq.~\eqref{eq:M0} we see that the order parameter vanishes continuously at $T_c$ (note that we have formulated the model in terms of $T^2-T_c^2$ instead of $T_c-T$; near $T_c$ the behavior is the same, up to redefinition of the coefficients). 

Two properties of Eq.~\eqref{eq:landau} are essential. 
\begin{enumerate}
\item $F$ contains only even powers of $M$: it is an analytic function of $M^2$. A term $-e|M|^3$ would produce a barrier between the two phases and turn the transition into a first-order one, in which $M$ jumps~\cite{Goldenfeld:1992qy}.
\item The coefficients do not depend on $M$; a term $M^4\ln M$ would make the quartic coefficient field dependent and destroy the simple laws that follow.
\end{enumerate}

For the Higgs field in a gauge theory, both troublesome terms are present at first sight. Massless gauge bosons give a cubic term, and quantum corrections give logarithms of the field. The question is therefore not whether a Landau description is possible in principle, but how and why the electroweak particle plasma removes these terms. 

\section{The Higgs condensate as a Landau order parameter}\label{sec:model}
The Higgs potential in the vacuum is
\begin{equation}
\begin{gathered}
V_0(\phi)=\frac{\lambda}{4}\left(\phi^2-v_0^2\right)^2,\\
\lambda=\frac{m_H^2}{2v_0^2}=0.129136\pm0.000227\,.
\end{gathered}\label{eq:Vtree}
\end{equation}
In the plasma every particle whose mass depends on $\phi$ adds a thermal mass to the Higgs field. At high temperature this is the textbook result~\cite{Dolan:1973qd,Carrington:1991hz,Kapusta:2007xjq}
\begin{equation}
\begin{gathered}
\Delta V(\phi,T)=\frac{c_h}{2}\,T^2\phi^2,\\ c_h=\frac{3g^2+g'^2}{16}+\frac{y_t^2}{4}+\frac{\lambda}{2}=0.398 ,\end{gathered}\label{eq:ch}
\end{equation}
with $g,g'$ the electroweak couplings  and $y_t=\sqrt2\,m_t/v_0=0.991364\pm0.001551$ the top-quark Yukawa coupling. The top quark contributes $62\%$ of $c_h$, the gauge bosons $22\%$ and the Higgs field itself $16\%$: the vacuum is melted mainly by the top quark.

Together, Eqs.~\eqref{eq:Vtree} and \eqref{eq:ch} have the Landau form~\eqref{eq:landau}. Allowing for an effective quartic coupling $\lambda_{\rm eff}$ in the plasma and writing the quadratic coefficient through the transition temperature,
\begin{equation}
V(\phi,T)-V(0,T)=\frac{c_h}{2}\left(T^2-T_c^2\right)\phi^2+\frac{\lambda_{\rm eff}}{4}\phi^4 ,\label{eq:landauHiggs}
\end{equation}
the condensate is
\begin{equation}
v^2(T)=\frac{c_h}{\lambda_{\rm eff}}\left(T_c^2-T^2\right)\simeq\frac{2c_hT_c^2}{\lambda_{\rm eff}}\left(1-T/T_c\right),\label{eq:landaulaw}
\end{equation}
which is the Landau law~\eqref{eq:M0}. The model then has one parameter, $\lambda_{\rm eff}$, whose natural value is the vacuum coupling $\lambda$.

As order parameter we use the condensate $v(T)$ at the minimum of the free energy. Its value
depends on the gauge, whereas the free energy at the minimum does not~\cite{Nielsen:1975fs}; we
therefore measure it by a physical quantity, the mass of the top quark, the particle most strongly
coupled to the Higgs field,
\begin{equation}
v(T)=\frac{\sqrt2\,m_t(T)}{y_t}\simeq\sqrt2\,m_t(T) ,\label{eq:orderparameter}
\end{equation}
where $m_t(T)$ is the part of the top-quark mass that couples left- and right-handed quarks. The left-handed top quark belongs to a doublet of the weak $SU(2)$, the right-handed one is a singlet, so such a mass requires the Higgs condensate. The thermal mass that every quark acquires in the plasma is the same for both chiralities and does not contribute. Thus in the Landau model $m_t(T)$ vanishes above $T_c$, unlike the masses of the $W$ and $Z$, which in
the plasma retain their Debye and magnetic screening masses at all temperatures. This said, in the lattice
crossover no physical quantity vanishes exactly; above $T_c$ the chiral mass of the top quark is small rather than zero.

At leading order 
\begin{equation}
T_c=v_0\sqrt{\frac{\lambda}{c_h}}=140\GeV;
\end{equation}
effects beyond the leading thermal mass raise it, and we take its value from the lattice. 

\section{Comparison with the lattice}\label{sec:lattice}
D'Onofrio and Rummukainen computed the Higgs condensate of the Standard Model on the lattice, in the continuum limit, and tabulated it from $140$ to $170\GeV$~\cite{DOnofrio:2015gop}. They define the crossover temperature by the maximum of the susceptibility of the condensate,
\begin{equation}
T_c=159.5\pm1.5\GeV ,\label{eq:Tclat}
\end{equation}
and find a smooth crossover a few GeV wide.

The lattice observable is the expectation value of the composite operator $\phi^\dagger\phi$, renormalized by additive subtractions in the three-dimensional effective theory~\cite{DOnofrio:2015gop}, from which $v^2_{\rm lat}=2\langle\phi^\dagger\phi\rangle T$. It is not the square of the mean-field condensate, and the two may differ by a constant. We therefore compare
\begin{equation}
v^2_{\rm lat}(T)=v^2(T)+c\,v_0^2 ,\label{eq:fitform}
\end{equation}
with $v(T)$ of Eq.~\eqref{eq:landaulaw}. The constant does not change the temperature dependence; its origin will be discussed elsewhere.

With $T_c$ of Eq.~\eqref{eq:Tclat}, a fit to the lattice data from $140$ to $155\GeV$, below the crossover region, gives
\begin{equation}
\lambda_{\rm eff}=0.13203\pm 0.00015,\qquad c=0.0932\pm0.0002,\label{eq:fitresult}
\end{equation}
with statistical errors; the rms deviation of the fit, $0.0017\,v_0^2$, is within the one per cent systematic uncertainty of the lattice data. This translates to
\begin{equation}
\lambda_{\mathrm{eff}}/\lambda=1.0224 \pm 0.0012
\end{equation}
and fitting $140$--$150$ or $145$--$155\GeV$ gives $\lambda_{\rm eff}/\lambda$ between $0.99$ and $1.06$. The choice of the fit window dominates the uncertainty, and we quote $\lambda_{\rm eff}/\lambda=1.02\pm0.04$. In the temperature range of the fit the effective self-coupling of the Higgs field in the plasma is close to its vacuum value. A positive $\lambda_{\rm eff}$ is the condition for the Landau transition: the free energy, Eq.~\eqref{eq:landauHiggs}, is then bounded from below in the transition region, and the condensate grows continuously from zero below $T_c$. In the case of a negative value, $\lambda_{\rm eff}<0$, Eq.~\eqref{eq:landaulaw} has no solution, and the state $\phi=0$ would become unstable without a continuous transition. This statement refers to the transition region, $T\simeq T_c$ and $\phi\lesssim v_0$. It is distinct from the question of the stability of the vacuum at large field values, which is decided by the running coupling $\lambda(\mu)$ at scales $\mu\gg v_0$~\cite{Buttazzo:2013uya}.

\begin{figure}[t]
\centering
\includegraphics[width=\columnwidth]{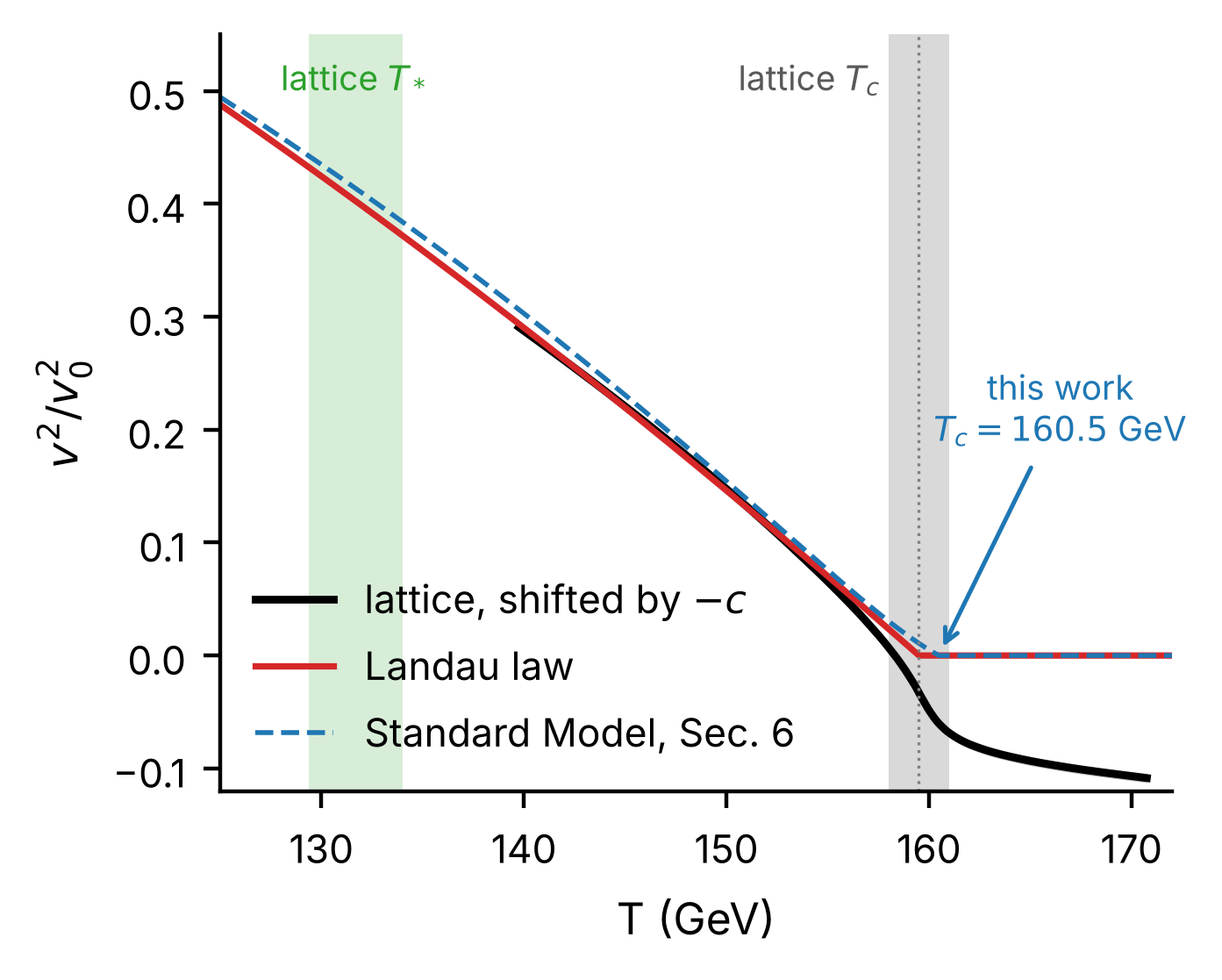}
\caption{Higgs condensate as a function of temperature. Black: lattice result~\cite{DOnofrio:2015gop}, shifted by the constant $c$ of Eq.~\eqref{eq:fitresult}, which is determined in the Higgs phase. Red: Landau law, Eq.~\eqref{eq:landaulaw}, with $T_c=159.5\GeV$ and $\lambda_{\rm eff}$ fitted from $140$ to $155\GeV$. Dashed: Standard-Model free energy with the back-reaction of the Higgs fluctuations, obtained in Sec.~\ref{sec:br}, which vanishes continuously at $T_c=160.5\GeV$. Grey band and dotted line: lattice $T_c=159.5\pm1.5\GeV$, Eq.~\eqref{eq:Tclat}; arrow: the Standard-Model transition temperature of this work, $T_c=160.5\GeV$, Eq.~\eqref{eq:Tcbr}, within the lattice band. Green band: lattice freeze-out temperature of baryon-number violation~\cite{DOnofrio:2014rug}.}
\label{fig:lattice}
\end{figure}

Figure~\ref{fig:lattice} shows the lattice condensate, shifted by the constant $c$, and the Landau law. Above about $156\GeV$ the lattice condensate leaves the Landau curve and approaches its symmetric-phase value smoothly: fluctuations of the Higgs field round off the corner of the mean-field solution, as expected for a crossover.

\section{Sphaleron in the Landau Model}
The physical condensate can be tested independently of $c$. Baryon number is violated in the hot Universe by sphaleron transitions over an energy barrier proportional to the condensate~\cite{Klinkhamer:1984di},
\begin{equation}
E_{\rm sph}(T)=\frac{4\pi\,v(T)}{g}\,\mathcal B\left(\frac{\lambda_{\mathrm{eff}}}{g^2}\right) \,.\label{eq:Esph}
\end{equation}
The function $\mathcal B$ varies slowly, from $1.56$ for $\lambda/g^2\to0$ to $2.72$ for $\lambda/g^2\to\infty$~\cite{Klinkhamer:1984di}; for the measured Higgs mass, $\lambda/g^2=m_H^2/8m_W^2=0.30$, interpolation of the values of in Table II of Ref.~\cite{Klinkhamer:1984di} gives $\mathcal B\simeq1.9$; this also agrees with the result from Eq.~(47) in~\cite{Matchev:2025ivr}. We emphasize that the calculation in~\cite{Klinkhamer:1984di} applies to the presented Landau model \eqref{eq:landauHiggs} for every $T$, with the only modification being the replacements $v_0\to v(T)$ and $\lambda\to\lambda_{\rm eff}$. However, since $\lambda_{\rm eff}\simeq\lambda$, Eq.~\eqref{eq:fitresult}, $\mathcal B$ keeps its vacuum value. We note that this model neglects the screening of the gauge fields inside the sphaleron by the plasma, on the scale of $\sim 1/m_W(T)$.

The sphaleron freeze-out occurs when the rate at which they change baryon number, $\Gamma_B\propto\Gamma_{\rm sph}/T^3$, falls below the expansion rate $H$ of the Universe~\cite{Funakubo:2009eg,Gan:2017mcv}. Based on the semiclassical rate $\Gamma_{\rm sph}\propto e^{-E_{\rm sph}/T}$ this gives a condition for $T_*$, the freeze-out temperature, up to logarithmic corrections from the prefactor of the rate. Based on ~\cite{Funakubo:2009eg,Gan:2017mcv,Senaha:2013fva}, we use the freeze-out condition
\begin{equation}
\frac{E_{\rm sph}(T_*)}{T_*}=40.5\pm 4.5\,.\label{eq:criterion}
\end{equation}
With the Landau condensate fit obtained and seen in Figure~\ref{fig:lattice} this gives
\begin{equation}
\begin{gathered}
T_*=130.1\GeV\text{ to }138.7\GeV\,,
\end{gathered}\label{eq:Tstar}
\end{equation}
where $v(T_*)=137\GeV\text{ to }160\GeV$; the uncertainty of $T_c$, Eq.~\eqref{eq:Tclat}, moves $T_*$ by approximately $\pm1.3\GeV$. 

The lattice group~\cite{DOnofrio:2014rug} computed the sphaleron rate directly, without the semiclassical approximation, and obtained $T_*=131.7\pm2.3\GeV$. Stated the other way around: at the lattice freeze-out temperature the Landau condensate gives $E_{\rm sph}/T_*=43.4$, with $41.0$ to $45.8$ across the lattice uncertainty, which is in good agreement with the semiclassical criterion. This agreement shows that the Landau condensate, $v(T)$, controls the physics of the barrier.

\section{The Standard-Model free energy in the plasma}\label{sec:SMfree}
The success of Eq.~\eqref{eq:landaulaw} is a surprise, because the temperature dependent effective potential $V(\phi, T)$ of a gauge theory cannot be expected, in general, to be an analytic (power law) function of $\phi^2$. Near $\phi=0$, $V(\phi, T)$ can contain
\begin{equation}
V(\phi,T)-V(0,T)=a_2\phi^2+a_3|\phi|^3+a_4\phi^4+b_4\,\phi^4\ln\frac{\phi}{T}+\dots .\label{eq:generalexp}
\end{equation}
Landau behavior requires $a_3=0$, $b_4=0$ and $a_4>0$. We next show how, within the Standard Model, known results of thermal field theory satisfy these requirements. We do this for the one-loop free energy with screening in this section and Sec.~\ref{sec:why}; the fluctuations of the Higgs field, which fix the transition temperature, follow in Sec.~\ref{sec:br}.

We start with consideration of the lowest order free energy that contains all the terms of Eq.~\eqref{eq:generalexp}: the one-loop free energy of the Standard Model, with the static gauge fields screened by the plasma. In the presence of the condensate the masses are
\begin{equation}
m_i(\phi)=m_i\,\frac{\phi}{v_0},\qquad i=t,b,W,Z,\label{eq:msphi}
\end{equation}
with the measured masses $m_t=172.60\pm 0.27$, $m_b=4.186\pm0.006$, $m_W=80.3625\pm0.0077$, $m_Z=91.1879\pm0.0020$ and $m_H=125.13\pm0.11\GeV$, which fix $g=0.652771\pm0.000063$, $g'=0.350046\pm0.000122$ (note that the errors of $g$ and $g'$ are anti-correlated) and $\lambda=0.129136\pm0.000227$ \cite{ParticleDataGroup:2026mpi}. The free energy is
\begin{equation}
\begin{split}
V(\phi,T)=\;&V_0(\phi)+\frac{\lambda}{4}T^2\phi^2+V_{\rm D}(\phi,T)+V_{\rm mag}(\phi,T)\\
&+\sum_{i}\Big[V_{{\rm CW},i}(\phi)+U_i(\phi,T)\Big].
\end{split}\label{eq:VSM}
\end{equation}
The second term is the thermal mass that the Higgs field and its three Goldstone partners give themselves at leading order, corresponding to the $\lambda/2$ term in $c_h$ in Eq.~\eqref{eq:ch}. Each species $i$ contributes its vacuum energy, the Coleman--Weinberg~\cite{Coleman:1973jx} term renormalized so that the measured masses and $v_0$ are preserved \cite{Anderson:1991zb}, 
\begin{equation}
V_{{\rm CW},i}=\frac{\eta_id_i}{64\pi^2}\left[m_i^4(\phi)\left(\ln\frac{m_i^2(\phi)}{m_i^2}-\frac32\right)+2m_i^2(\phi)m_i^2\right],\label{eq:VCW}
\end{equation}
and its thermal free energy
\begin{equation}
U_i=\eta_id_iT\int\frac{d^3p}{(2\pi)^3}\ln\left(1-\eta_i e^{-\sqrt{p^2+m_i^2(\phi)}/T}\right),\label{eq:Us}
\end{equation}
with $d_i=12,12,6,3$ states for $t,b,W,Z$, and $\eta_i=-1$ for fermions and $+1$ for bosons. 

Electric (longitudinal) static fields are screened at the Debye length $1/m_{\rm D}$, as in any plasma~\cite{Kapusta:2007xjq}. Magnetic (transverse) static fields of a non-Abelian gauge theory are also screened, at the length $1/m_{\rm mag}$ with $m_{\rm mag}\propto g^2T$, a non-perturbative effect~\cite{Linde:1980ts,Kajantie:1995dw} established by lattice studies~\cite{Heller:1997nqa,Bali:1993tz}. 
Replacing, in the static term only, the vacuum propagator by the screened propagator sums the ring diagrams \cite{Carrington:1991hz,Arnold:1992rz}. The longitudinal modes carry the Debye masses squared of the SU(2) and U(1) fields, $\frac{11}{6}g^2T^2$ and $\frac{11}{6}g'^2T^2$ \cite{Kapusta:2007xjq}; for the neutral pair the Higgs and Debye terms are diagonal in different bases, and $V_{\rm D}$ uses the eigenvalues of the $2\times2$ mass matrix \cite{Carrington:1991hz}, leading to \begin{equation}
\begin{split}
V_{\mathrm{D}} =-\frac{T}{12\pi}\Big[&2\Big(\big(m_W^2(\phi)+m_{\rm D}^2\big)^{3/2}-m_W^3(\phi)\Big)\\
&+\mathrm{tr}(A^{3/2})-m_Z^3(\phi)\Big],
\end{split}\label{eq:Vdebye_obs}
\end{equation}
where 
\begin{equation}
\begin{split}A\equiv\;&m_Z^2(\phi)\begin{pmatrix}c_W^2&-s_Wc_W\\-s_Wc_W&s_W^2\end{pmatrix} +\begin{pmatrix}m_{\rm D}^2&0\\0&m_{\rm D}^{\prime\,2}\end{pmatrix},\end{split}\label{eq:Amatrix}
\end{equation}
with $c_W\equiv\cos\theta_W$ and $s_W\equiv\sin\theta_W$,
the Debye masses of the SU(2) and U(1) fields are
\begin{equation}
m_{\rm D}^2\equiv\frac{11}{6}g^2T^2,\qquad m_{\rm D}^{\prime\,2}\equiv\frac{11}{6}g^{\prime2}T^2,\label{eq:mD}
\end{equation}
and
\begin{equation}
\cos^2\theta_W=\frac{m_W^2}{m_Z^2}=0.777 .\label{eq:cosW}
\end{equation}

The transverse modes of the SU(2) fields carry the magnetic mass
\begin{equation}
m_{\rm mag}=C\,g^2T,\label{eq:mmag}
\end{equation}
which enters the $W$ fully and the $Z$ with the weight $\cos^2\theta_W=m_W^2/m_Z^2$ of its SU(2) component, while the photon stays unscreened:
\begin{equation}
\begin{split}
V_{\rm mag} =-\frac{T}{6\pi}&\Big[2\big(m_W^2(\phi)+m_{\rm mag}^2\big)^{3/2}\!\!\!\!-2m_W^3(\phi)\\
&+\big(m_Z^2(\phi)+\cos^2\theta_W\,m_{\rm mag}^2\big)^{3/2}\!\!\!\!-m_Z^3(\phi)\Big].
\end{split}\label{eq:Vmag}
\end{equation}
For $m_Z(\phi)\gg m_{\rm mag}$ this is the heavy eigenvalue of the transverse neutral mass matrix, Eq.~\eqref{eq:Amatrix} with $m_{\rm D}^2\to m_{\rm mag}^2$ and $m_{\rm D}^{\prime\,2}\to0$, since an Abelian field is not magnetically screened.

The magnetic mass is a known property of the non-Abelian plasma: thermal perturbation theory is infrared divergent without it \cite{Linde:1980ts}, and the static magnetic sector reduces to three-dimensional Yang--Mills theory, which has a mass gap proportional to its only scale, $g^2T$ \cite{Kajantie:1995dw}. Its coefficient is known to about $30\%$: $C=0.28$ from a gap equation \cite{Buchmuller:1994qy} and $C=0.46$ from the lattice magnetic propagator \cite{Heller:1997nqa}, consistent with the spatial string tension \cite{Bali:1993tz}. Every quantity in Eq.~\eqref{eq:VSM} is then fixed by measured masses, apart from $C$ in the range $0.28$ to $0.46$.

For $C=0.28$ the curvature of Eq.~\eqref{eq:VSM} at $\phi=0$, the coefficient $a_2$ of Eq.~\eqref{eq:generalexp} (\ref{app:fits}), vanishes at $T_c^{(1)}=155.5\GeV$, the one-loop transition temperature, and at $155.8$ and $156.3\GeV$ for $C=0.34$ and $0.46$ respectively. In the following we analyze Eq.~\eqref{eq:VSM} at the temperature $T_c^{(1)}$ and show that the cubic and logarithm terms in \eqref{eq:generalexp} at our precision level practically cancel, thus enabling a Landau model of the transition. 

\section{Why the cosmic EW plasma makes the transition Landau-like}\label{sec:why}

In this section we discuss why the transition is Landau-like, i.e., why the non-analytic terms in \eqref{eq:generalexp} are absent from the free energy, Eq.~\eqref{eq:VSM}. The argument is qualitative and uses standard results of thermal field theory; the coefficients of the individual terms of Eq.~\eqref{eq:VSM}, which confirm it quantitatively, are given in \ref{app:fits}.

\subsection{The cubic term and screening}\label{sec:cubic}
In thermal field theory a field at temperature $T$ is decomposed into modes oscillating in imaginary time with frequencies $2\pi nT$. Only the static modes, $n=0$, of bosons can produce a cubic term; fermions have no static modes. A static boson mode of mass $m$ contributes a term $-\frac{T}{12\pi}\,m^3$ to the free energy~\cite{Kapusta:2007xjq}.
For the $W$ and $Z$, $m\propto\phi$, so each of their three polarizations adds a term $\propto-T|\phi|^3$:
\begin{equation}
a_3^{(0)}=-\frac{T}{4\pi}\,\frac{2m_W^3+m_Z^3}{v_0^3}\simeq-1.5\GeV\quad(T\simeq T_c^{(1)}).\label{eq:a3}
\end{equation}
This is the term that made the electroweak transition first order in early perturbative studies~\cite{Anderson:1991zb,Arnold:1992rz,Gleiser:1992ch}.

As discussed above, the plasma does not allow a static gauge field to stay massless, leading to the terms \eqref{eq:Vdebye_obs} and \eqref{eq:Vmag}. The static mode then has mass $\sqrt{m^2(\phi)+\Pi}$, with $\Pi=m_{\rm D}^2$ or $m_{\rm mag}^2$, and its contribution $\Delta V_{\rm st}$, with $m\equiv m(\phi)$, becomes
\begin{equation}
\begin{split}
\Delta V_{\rm st}(\phi)-\Delta V_{\rm st}(0)&=-\frac{T}{12\pi}\Big[\big(m^2+\Pi\big)^{3/2}-\Pi^{3/2}\Big]\\
&\simeq-\frac{T}{8\pi}\,\Pi^{1/2}\,m^2-\frac{T}{32\pi}\,\frac{m^4}{\Pi^{1/2}},
\end{split}\label{eq:screened}
\end{equation}
which for $m^2\ll\Pi$ is a series in $m^2\propto\phi^2$: we emphasize that the cubic term has been replaced by contributions to the $\phi^2$ and $\phi^4$ coefficients.

\begin{figure*}[t]
\centering
\includegraphics[width=\textwidth]{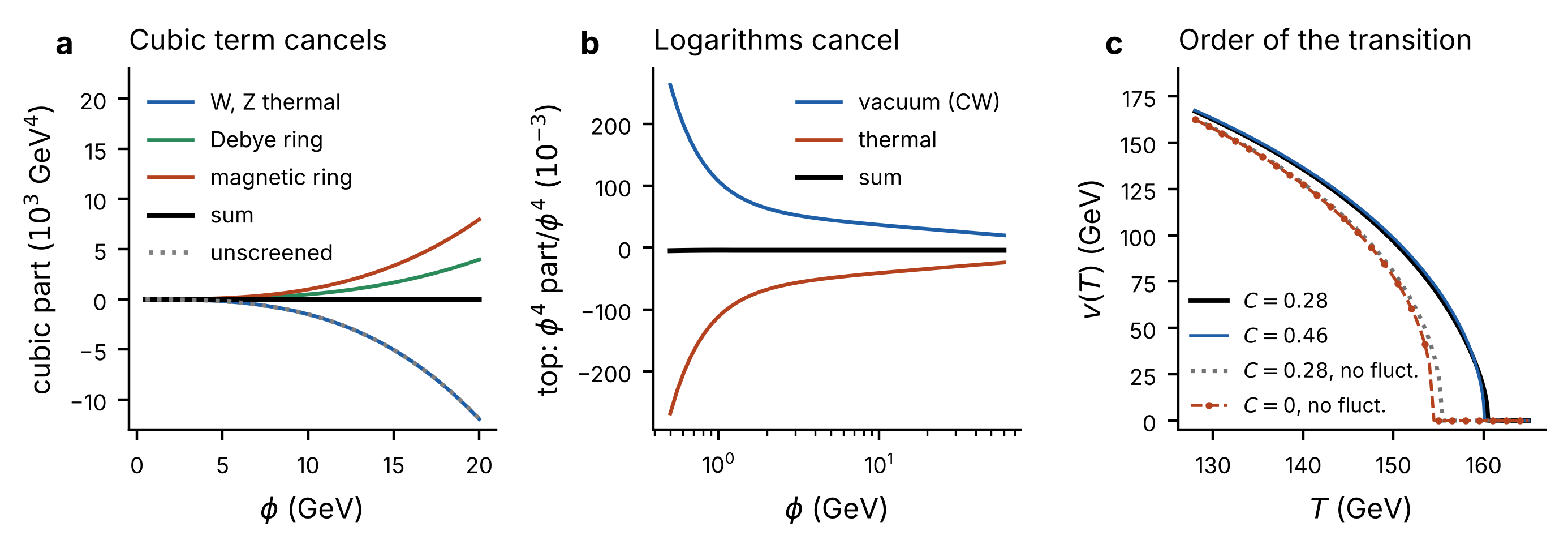}
\caption{The Standard-Model free energy, Eq.~\eqref{eq:VSM}, with the measured masses. (a) At $T_c^{(1)}=155.5\GeV$ ($C=0.28$): cubic part (fitted $\phi^2$ and $\phi^4$ terms removed, \ref{app:fits}) of the $W$ and $Z$ thermal free energy, which coincides with the unscreened term of Eq.~\eqref{eq:a3} (dotted), of the Debye and magnetic ring terms, and of their sum. (b) Top quark: $\phi^4$ part divided by $\phi^4$ for the vacuum and thermal terms and their sum; the opposite logarithmic slopes cancel. (c) Condensate at the minimum of the free energy. Solid lines: free energy of this work, $V+V_{\rm br}$, Eqs.~\eqref{eq:VSM} and \eqref{eq:Vbr} of Sec.~\ref{sec:br}, for $C=0.28$ and $0.46$, leading to a continuous transition at $T_c=160.5$ and $160.1\GeV$. Dotted: $C=0.28$ without the Higgs fluctuations, Eq.~\eqref{eq:VSM} alone, continuous at $155.5\GeV$. Dashed: $C=0$, i.e.\ without magnetic screening and without the Higgs fluctuations, first order at $154.3\GeV$.}
\label{fig:cancel}
\end{figure*}

Debye screening removes the longitudinal third of Eq.~\eqref{eq:a3}, magnetic screening the transverse two thirds. That a magnetic mass would weaken or remove the first-order character of the transition was anticipated in model studies~\cite{Karsch:1994ai}. The magnetic screening of the plasma is what turns the electroweak transition into the textbook case of Eq.~\eqref{eq:landau}. The evaluation of Eq.~\eqref{eq:VSM} at $T_c^{(1)}$ confirms this: the three contributions cancel to better than one per cent, see Fig.~\ref{fig:cancel}(a) and \ref{app:fits}.

Eq.~\eqref{eq:Vmag} holds for $m_Z(\phi)\gg m_{\rm mag}$. Near $\phi=0$ the light, hypercharge-like transverse mode, of mass $\simeq s_W m_Z(\phi)$, is not magnetically screened, since an Abelian field is not, and keeps a small cubic term, about $3\%$ of Eq.~\eqref{eq:a3}. In mean field it would produce a jump of the condensate of about $1\GeV$, far below the width of the lattice crossover; it is of the size of the effects that round the transition into a crossover, and it indicates the precision of the one-loop analysis.

\subsection{The logarithms: cancellation of vacuum and thermal contributions}\label{sec:CWlog}
Each particle contributes a vacuum (Coleman--Weinberg) term \eqref{eq:VCW} and a thermal term \eqref{eq:Us} to the free energy. Both contain the logarithm of the mass, with opposite signs~\cite{Dolan:1973qd,Carrington:1991hz}:
\begin{equation}
\begin{split}
&\frac{\eta_i d_i}{64\pi^2}\,m_i^4(\phi)\left[\ln\frac{m_i^2(\phi)}{m_i^2}-\frac{3}{2}-\ln\frac{m_i^2(\phi)}{a_iT^2}\right]\\
&\qquad=\frac{\eta_i d_i}{64\pi^2}\,m_i^4(\phi)\left[\ln\frac{a_iT^2}{m_i^2}-\frac{3}{2}\right],
\end{split}\label{eq:logcancel}
\end{equation}
with $\ln a_b=5.408$ for bosons, $\ln a_f=2.635$ for fermions, $d_i$ the degeneracy (spin, color etc) as before, and $\eta_i=\pm1$ for bosons and fermions. The vacuum theory is fixed by the measured masses. The contribution from the plasma cancels the field-dependent logarithm, so that $b_4=0$ in Eq.~\eqref{eq:generalexp}; for the top quark the vacuum and thermal values of $b_4$ cancel to $0.03\%$, see Fig.~\ref{fig:cancel}(b) and \ref{app:fits}. What remains, the right-hand side of Eq.~\eqref{eq:logcancel}, is analytic in $\phi^2$ and contributes a finite thermal shift of the $\phi^4$ coefficient from $\lambda$ to $\lambda_{\mathrm{eff}}$.

\subsection{The quadratic coefficient: How the vacuum melts}
With the non-analytic terms canceled, the order parameter is controlled by the $\phi^2$ coefficient $a_2$. Its contributions, the tree-level term, the thermal masses from the top quark, from the Higgs and Goldstone fields and from the screened $W$ and $Z$, are each analytic in $T^2$, and the top quark again provides most of the cancellation of the tree-level term, as in Eq.~\eqref{eq:ch}. The coefficient $a_2$ therefore passes through zero linearly in $T^2$ at $T_c^{(1)}$, as in the Landau model, Eq.~\eqref{eq:landauHiggs}, with a slope close to the leading-order value of $c_h$ (\ref{app:fits}).

\subsection{The quartic coefficient}\label{sec:quartic}
The quartic coefficient must be positive: this keeps the free energy bounded from below near $\phi=0$, the stability required by the Landau model ($b>0$ in Eq.~\eqref{eq:landau}), and it is the condition for a continuous transition, Sec.~\ref{sec:lattice}. Once the logarithms cancel, the $\phi^4$ coefficient of Eq.~\eqref{eq:VSM} is   shifted by the analytic remainders of Eq.~\eqref{eq:logcancel} and by the $\phi^4$ terms of the screened static modes, Eq.~\eqref{eq:screened}. The magnetic screening reduces it most, but it stays positive throughout the range of $C$ given above (\ref{app:fits}).

\subsection{The order of the transition}
The cancellations illustrated in Fig.~\ref{fig:cancel}(a,b) make the transition continuous: with no cubic term, no logarithm and a positive $\phi^4$ coefficient, the free energy has   the form of Eq.~\eqref{eq:landau}. Figure~\ref{fig:cancel}(c) shows the condensate at the minimum of Eq.~\eqref{eq:VSM} (dotted line for $C=0.28$): it vanishes continuously at $T_c^{(1)}$, following $v^2\propto (T_c^{(1)})^{2}-T^2$.

Without the magnetic mass, $C=0$ (dashed line), the transverse cubic term survives, a barrier appears, and the condensate jumps from zero to $17\GeV$  at $154.3\GeV$: a first-order transition. The small hypercharge-like cubic term of Sec.~\ref{sec:cubic} gives a jump of about $1\GeV$, well below the width of the lattice crossover region, where the Landau model is already known to break down; see Fig.~\ref{fig:lattice}.

\section{Towards the precise transition
temperature}\label{sec:br}

We now consider the back-reaction of the fluctuations of the Higgs field about $\phi$  on the other particles. It is needed because the one-loop free energy, Eq.~\eqref{eq:VSM}, treats the condensate as a fixed background for these particles. In the plasma the Higgs field fluctuates about $\phi$: the radial (Higgs) mode and the three Goldstone modes each have the thermal mean square $\langle\Delta h^2\rangle=\langle\Delta G^2\rangle=T^2/12$ at high temperature. The particles that obtain their mass from the Higgs field therefore see a fluctuating mass, and their free energy must be averaged over these fluctuations.  We note that the value $T^2/12$ is the massless limit; at the transition the Higgs mass is about $0.15\,T$, and the correction is small. 

Expanding each term $X(\phi)$ of Eq.~\eqref{eq:VSM} that depends on the field through the masses, $X=U_i,\,V_{{\rm CW},i},\,V_{\rm D},\,V_{\rm mag}$, to second order in the fluctuations, the radial mode contributes $\frac12X''\langle\Delta h^2\rangle$ and the three Goldstone modes, which rotate the field vector and change its length only at second order,  contribute $\frac32(X'/\phi)\langle\Delta G^2\rangle$. 

This back-reaction of the Higgs fluctuations on the other particles adds to the free energy
\begin{equation}
\begin{split}V_{\rm br}=\;&\frac{T^2}{24}\sum_X\Big[X''(\phi)-X''(0)\Big]\\&+\frac{T^2}{8}\sum_X\left[\frac{X'(\phi)}{\phi}-\frac{X'(\phi)}{\phi}\Big|_{0}\right],\end{split}\label{eq:Vbr}
\end{equation}
which is the second-order term of Feynman's variational principle with a Gaussian ensemble of Higgs fluctuations~\cite{Feynman:1986ey}.

The free energy of this work is $V+V_{\rm br}$, with $V$ of Eq.~\eqref{eq:VSM}; $T_c^{\rm SM}$ is the temperature at which its curvature at $\phi=0$ vanishes. With Eq.~\eqref{eq:Vbr} added  (its evaluation is described in \ref{app:fits}), the curvature at $\phi=0$ vanishes at
\begin{equation}
T_c^{\rm SM}=160.49\GeV\label{eq:Tcbr}
\end{equation}
for $C=0.28$, and at $160.20$ and $160.10\GeV$ for $C=0.34$ and $0.46$, within the lattice value $159.5\pm1.5\GeV$, Eq.~\eqref{eq:Tclat}.

The back-reaction adds a negative contribution to $a_2$, which raises the transition temperature by $5\GeV$, to the lattice value. It leaves the cubic coefficient zero within our precision and raises the quartic coefficient (\ref{app:fits}). The transition remains continuous (solid lines in Fig.~\ref{fig:cancel}(c)): the fluctuations of the Higgs field leave the Landau form intact.

We note that the lattice fit of Sec.~\ref{sec:lattice} holds $c_h$ at its textbook value, Eq.~\eqref{eq:ch}, and therefore measures only the ratio $c_h/\lambda_{\rm eff}$ that fixes the slope of $v^2(T)$, Eq.~\eqref{eq:landaulaw}. Fitted in the same way, the condensate of $V+V_{\rm br}$ gives $c_h/\lambda_{\rm eff}=2.94$, compared with $3.01$ from the lattice: the Standard-Model free energy reproduces the slope of the lattice condensate to $3\%$ (dashed line in Fig.~\ref{fig:lattice}).

The back-reaction is part of the two-loop free energy. Other two-loop terms of similar size, such as the QCD correction to the top-quark loop and the gauge-boson sunset diagrams~\cite{Arnold:1992rz}, are not included; the shift of $T_c$ from $155.5$ to $160.5\GeV$ indicates the size of the corrections beyond one loop, and the agreement with the lattice value to better than its error should not be read as a precision result. What the comparison with the lattice does indicate is that these corrections do not change the analytic structure found in Sec.~\ref{sec:why}.

\section{Discussion of transition properties}\label{sec:discussion}

The language of Landau and Ginzburg has been used for the electroweak transition before, in the era when the Higgs boson was expected to be light and the transition first order: the electroweak potential near $\phi=0$ was mapped onto a Ginzburg--Landau theory, and its cubic term was identified as the origin of the first-order transition~\cite{Gleiser:1992ch}. In superconductors the analogous coupling of the order parameter to a gauge field can turn a continuous transition into a weakly first-order one~\cite{Halperin:1973jh}. For the measured Higgs mass the lattice shows that no first-order transition occurs~\cite{Kajantie:1996mn,DOnofrio:2015gop}, and it is often stressed that a gauge theory has no local order parameter in Landau's sense~\cite{Elitzur:1975im,Gould:2022ran}. 

Our point is different. The free energy at its minimum is gauge independent~\cite{Nielsen:1975fs}; the condensate itself is not, and we measure it by a physical quantity, the mass of the top quark. The plasma makes the free energy analytic in the condensate, so that Landau's description applies. In Landau's language, the absence of an exact order parameter can be modeled via a small term linear in the order parameter, as for a magnet in an external field~\cite{Goldenfeld:1992qy}, which rounds the transition into the crossover seen on the lattice. Outside a crossover region of a few GeV around $T_c$ the Landau law then describes the lattice condensate, and it predicts the sphaleron freeze-out temperature correctly.

The Landau model leaves one number to the microscopic theory: $T_c$. At leading order it is $140\GeV$, while the lattice gives $159.5\GeV$; the difference is the sum of the effects beyond the leading thermal mass. We have computed it within the Standard Model in Secs.~\ref{sec:SMfree}--\ref{sec:br}. The one-loop screened free energy gives $T_c^{(1)}=$ $155.5$ to $156.3\GeV$, Sec.~\ref{sec:SMfree}; the fluctuations of the Higgs field bring it to $T_c^{\rm SM}=$ $160.5\GeV$, within the lattice error (Sec.~\ref{sec:br}). Since all Standard-Model masses follow the condensate, Eq.~\eqref{eq:scaling}, the Landau law also gives the temperature dependence of the entire particle spectrum in the primordial Universe through the known Yukawa couplings.

\section{Summary and Conclusions}
We have shown that Landau's theory of continuous phase transitions describes accurately the melting of the Higgs vacuum condensate in the hot primordial Universe. Adopting the transition temperature from the lattice and the textbook form of thermal masses, the lattice condensate below the crossover region follows between $140$ and $155\GeV$ the Landau law with the vacuum value of the Higgs self-coupling within a few per cent, and determines the constant shift between the lattice observable and the Higgs condensate.

Without further input the Landau-Higgs condensate predicts the freeze-out of baryon-number violation between $130$ and $139\GeV$, in agreement with the lattice value $131.7\pm2.3\GeV$. Considered at the lattice determined freeze-out temperature, the Landau condensate model gives a sphaleron barrier of $43.4$ times the temperature, in the middle of the range expected from the semiclassical rate. 

We explained in detail the mechanisms underlying why such a simple description is effective. Considering the one-loop free energy within the Standard Model, incorporating screening by the plasma, and evaluated with the measured masses we show near cancellation of the non-analytic terms, the quadratic coefficient changes sign linearly in $T^2$ and the quartic coefficient stays positive. Therefore we find the Landau model intrinsic to electroweak theory in the plasma. 

The key physical mechanisms underlying the effectiveness of the Landau model for the electroweak transition are: 1) The electroweak plasma screening of the gauge fields, which removes the cubic term in the free energy; 2) at finite temperature, the infrared scale of the logarithm is the temperature, not the Higgs field as is the case in the zero-temperature study of Coleman and Weinberg~\cite{Coleman:1973jx}.

Our arguments clearly show that the Landau form is not an assumption added to electroweak theory: it follows from the Standard-Model free energy considering thermal plasma effects, once the screening that the plasma necessarily provides is included. While each term is relevant, our results indicate that the magnetic screening of the non-Abelian fields is the crucial factor in making the transition continuous. It is very interesting to recognize that the properties of the thermal particle plasma, not the details of the vacuum theory, determine how the Higgs vacuum melts. 

Finally, to achieve agreement of the analytical theoretical phase boundary temperature with the lattice it was necessary to include, at second order, the back-reaction of the Higgs fluctuations on the masses of all contributing (heavy) particles. Including the thermal fluctuations of the Higgs field, the transition remains continuous and occurs at $T_c=160.5\GeV$, placing it within the lattice error band.

The semi-analytical model, and associated insight, presented here  enables future consideration of models which allow (baryon) inhomogeneities, domain formation in extensions of the Standard Model, and other often discussed deviations from standard cosmology. Such effects are difficult if not impossible to explore on the lattice but can now be addressed using the methods, and associated insights into the thermal particle plasma,  that are  developed in this work. 

\appendix
\section{Coefficients of the free energy}\label{app:fits}
\emph{Method.} Each term $X$ of Eq.~\eqref{eq:VSM}, and $V_{\rm br}$ of Eq.~\eqref{eq:Vbr}, is taken relative to $\phi=0$, $X(\phi)-X(0)$, with $X(0)$ subtracted exactly. Its coefficients in Eq.~\eqref{eq:generalexp} are obtained by a least-squares fit of
\begin{equation}
X(\phi)-X(0)=a_2^X\phi^2+a_3^X|\phi|^3+a_4^X\phi^4\;\big[+\,b_4^X\phi^4\ln\phi\big]\label{eq:fitX}
\end{equation}
at 20 points between $\phi=0.25$ and $5\GeV$, with the term in brackets included only where the logarithm is examined; the scale of the logarithm affects $a_4^X$ of that fit, not $b_4^X$. The coefficients of a sum of terms are the sums of the coefficients, and $a_j$ without superscript refers to the total. $T_c^{(1)}$ and $T_c^{\rm SM}$ are the temperatures at which $a_2$ of Eq.~\eqref{eq:VSM}, and of $V+V_{\rm br}$, vanishes. The numbers below are for $C=0.28$; the Python program that produces them and Fig.~\ref{fig:cancel} is available with this manuscript, see the Data Availability Statement.

\emph{Cubic coefficient, Sec.~\ref{sec:cubic}.} At $T_c^{(1)}=155.5\GeV$ the thermal free energy of the $W$ and $Z$, $X=U_W+U_Z$ of Eq.~\eqref{eq:Us}, gives $a_3^X=-1.486\GeV$, reproducing Eq.~\eqref{eq:a3}, $-1.489\GeV$ at this temperature. The Debye ring term, $X=V_{\rm D}$, adds $+0.496\GeV$, one third, and the magnetic ring term, $X=V_{\rm mag}$, $+0.992\GeV$, two thirds. The sum is $a_3=+0.0025\GeV$, $0.2\%$ of the unscreened value (Fig.~\ref{fig:cancel}(a)). With the exact transverse neutral mass matrix in place of Eq.~\eqref{eq:Vmag}, the light, hypercharge-like mode keeps its cubic term, and $a_3=-0.042\GeV$, $3\%$ of the unscreened value; in mean field this gives a jump of the condensate of about $1\GeV$, and $T_c^{(1)}$ moves by $0.06\GeV$.

\emph{Logarithm, Sec.~\ref{sec:CWlog}.} For the top quark, the vacuum term, $X=V_{{\rm CW},t}$, gives $b_4^X=-9.175\times10^{-3}$, and the thermal term, $X=U_t$, at $T_c^{(1)}$ gives $b_4^X=+9.172\times10^{-3}$; the sum, $b_4=-3\times10^{-6}$, is $0.03\%$ of either (Fig.~\ref{fig:cancel}(b)). For the $W$ and $Z$ the residue is below $10^{-7}$.

\emph{Quadratic coefficient.} Fitting $a_2$ of Eq.~\eqref{eq:VSM} between $150$ and $160\GeV$ gives
\begin{equation}
a_2(T)=0.184\left(T^2-(T_c^{(1)})^{2}\right),\label{eq:a2T}
\end{equation}
i.e.\ $c_h=0.368$ in Eq.~\eqref{eq:landauHiggs}, close to the leading value $0.398$ of Eq.~\eqref{eq:ch}; the difference comes from the screening terms. At $T_c^{(1)}$ the tree-level value, $-\lambda v_0^2/2=-3914\GeV^2$, is canceled by the top quark, $+2413\GeV^2$ ($62\%$), the Higgs and Goldstone thermal mass, $+780\GeV^2$ ($20\%$), and the screened $W$ and $Z$, $+720\GeV^2$ ($18\%$).

\emph{Quartic coefficient, Sec.~\ref{sec:quartic}.} At $T_c^{(1)}$, $a_4=0.0212$, i.e.\ $\lambda_{\rm eff}=4a_4=0.66\,\lambda$, with the budget
\begin{equation}
\begin{split}\frac{\lambda_{\rm eff}}{\lambda}=\;&1.00-0.13\,(t)+0.03\,(W,Z)\\
&-0.02\,(\text{Debye})-0.23\,(\text{mag})\simeq0.66,
\end{split}\label{eq:quartic}
\end{equation}
where the entries $(t)$ and $(W,Z)$ are the finite remainders of Eq.~\eqref{eq:logcancel}, vacuum and thermal terms together, after the cancellation of the logarithms. Over $140$ to $155\GeV$ the condensate of Eq.~\eqref{eq:VSM} follows $v^2\propto (T_c^{(1)})^{2}-T^2$ with an average $\lambda_{\rm eff}=0.79\,\lambda$.

\emph{Order of the transition.} Without the magnetic mass, $C=0$, the condensate jumps from zero to $17\GeV$, $0.07\,v_0$, at $154.3\GeV$; without Debye screening as well, the jump grows to $24\GeV$ at $149.8\GeV$.

\emph{Fluctuations of the Higgs field, Sec.~\ref{sec:br}.} All derivatives in Eq.~\eqref{eq:Vbr} are evaluated analytically and the limits at $\phi=0$ are taken exactly: those of $U_i$ are thermal integrals of the same form as Eq.~\eqref{eq:Us}, those of $V_{{\rm CW},i}$ follow from Eq.~\eqref{eq:VCW}, and those of the ring terms from the closed-form eigenvalues of the matrix $A$, Eq.~\eqref{eq:Amatrix}. At $T_c^{\rm SM}$ the tree-level quadratic term, $-3914\GeV^2$, is balanced by the top quark, $+2608\GeV^2$, the Higgs and Goldstone thermal mass, $+832\GeV^2$, the screened $W$ and $Z$, $+765\GeV^2$, and the back-reaction, $a_2^X=-293\GeV^2$ for $X=V_{\rm br}$. The cubic coefficient of the total is $a_3=0.002\GeV$. The quartic coefficient is $a_4=0.0443$, i.e.\ $\lambda_{\rm eff}=1.37\,\lambda$: the back-reaction adds $+0.72$ to the budget of Eq.~\eqref{eq:quartic}. The condensate is $135\GeV$ at $140\GeV$, $97\GeV$ at $150\GeV$ and $18\GeV$ at $160\GeV$.

We emphasize that these local coefficients at $T_c^{\rm SM}$ are not what the lattice fit of Sec.~\ref{sec:lattice} measures. In the full model both coefficients of Eq.~\eqref{eq:landauHiggs} change: the slope of $a_2$ gives $c_h=0.337$, and $\lambda_{\rm eff}$ varies with $T$. Fitting the condensate of $V+V_{\rm br}$ between $140$ and $155\GeV$ in the same way as the lattice data, with the textbook $c_h$, gives $\lambda_{\rm eff}=1.05\,\lambda$, i.e.\ $c_h/\lambda_{\rm eff}=2.94$, the value quoted in Sec.~\ref{sec:br}.

\begin{acknowledgements}
We thank M.~D'Onofrio and K.~Rummukainen for making their lattice data publicly available as an ancillary file at arXiv:1508.07161 [hep-ph].
\end{acknowledgements}

\medskip\noindent\textbf{AI Use Statement} 
The creation of this manuscript was assisted by Claude -- Anthropic (model Opus 5.5, medium): The initial analysis of lattice data and several initial iterations of this manuscript, as well as development of the figures, were created under the direction of the authors who take full responsibility for the content. 
The numerical method of solution was obtained by Claude and was extended by analytical method obtained by authors (ancillary file \texttt{LandauTc.py}); both methods agree to all significant digits.

\medskip\noindent\textbf{Data Availability Statement} The lattice data used are those of Ref.~\cite{DOnofrio:2015gop}. The Python program that solves the Standard-Model free energy of Secs.~\ref{sec:SMfree}--\ref{sec:br}, including the Higgs fluctuations, with analytic derivatives, and produces every number of  these sections and \ref{app:fits} and Fig.~\ref{fig:cancel}, and the program that produces the fit and Fig.~\ref{fig:lattice}, are made available as ancillary files on the arXiv page of this manuscript.

\bibliographystyle{sn-aps}
\bibliography{Landau2h}

\end{document}